\documentclass{iopjournal}

\usepackage{graphicx}
\usepackage[numbers,sort&compress]{natbib}

\usepackage{orcidlink}
\usepackage{amsmath}
\usepackage{lmodern}
\usepackage{ragged2e}
\usepackage{blindtext}

\begin{document}

\articletype{Article type} 

\title{Evolution of anisotropy fields and Curie temperature in ultra-thin self-intercalated $Fe_5GeTe_2$ epitaxial films probed by multimode X-ray magnetic circular dichroism}

\author{Calisa Carolina da S. Dias de Oliveira$^1$$^\dagger$ \footnote{$\dagger$ These authors contributed equally to this work.}\orcidlink{0000-0000-0000-0000} Pradyumna Gunvant Bawankule$^1$$^\dagger$\orcidlink{0000-0000-0000-0000} Mindaugas Silinskas $^3$\orcidlink{0000-0000-0000-0000} Stuart Parkin $^3$\orcidlink{0000-0000-0000-0000} Pierluigi Gargiani$^2$\orcidlink{0000-0000-0000-0000} Amilcar Bedoya-Pinto$^{1,*}$\orcidlink{0000-0000-0000-0000}}

\affil{$^1$ Institute of Molecular Science, University of Valencia, Paterna, Spain}

\affil{$^2$ ALBA Synchrotron Light Source, Barcelona, Spain}

\affil{$^3$ NISE Department, Max Planck Institute of Microstructure Physics, Halle, Germany}

\affil{$^*$Author to whom any correspondence should be addressed.}

\email{amilcar.bedoya@uv.es}


\begin{abstract}
\justifying
One of the challenges in 2D magnetism is achieving atomic-scale control over magnetic properties above room temperature, where growth methods such as molecular beam epitaxy (MBE) play an essential role. This study investigates the thickness-dependent magnetic properties of epitaxially grown, self-intercalated van der Waals $Fe_{5}GeTe_{2}$ thin films on $Al_2O_3 (0001)$ substrates. We employ multimode X-ray magnetic circular dichroism (XMCD) to understand how dimensional reduction impacts magnetic ordering at the ultrathin limit, with film thickness ranging from 11 nm to 5 nm. The results show that even down to 5 nm ($\sim$ 1.8 unit cells), the films retain an in-plane magnetic easy axis with an effective total magnetic moment of 1.34 $\mu_B$/atom, slightly lower than thicker self-intercalated films. While the magnetic anisotropy field ($H_K$) drops abruptly by $\sim$50$\%$ at this minimal thickness, the Curie temperature ($T_C$) remains above 370K for all studied samples. These findings confirm that the effect of iron self-intercalation induced by the growth process successfully preserves magnetization values and high $T_C$ down to the few-layer regime, whereas the drastic reduction of $H_K$ is mainly driven by the thickness-dependent orbital moment anisotropy ($\Delta m_L$) determined by XMCD sum rules.
\end{abstract}

\section{Introduction}
\justifying
Surface science offers powerful methodologies for tuning and characterizing the electronic and magnetic properties of low-dimensional systems. In this context, X-ray Magnetic Circular Dichroism (XMCD) \cite{van1986experimental} is an exceptional synchrotron-based technique that delivers high-sensitivity and element-specific magnetic information, beyond traditional bulk magnetic measurements, and is therefore well-suited for characterizing the magnetic properties of ultra-thin films and multilayers. Employing the difference in the absorption of left ($I^-)$ and right ($I^+$) circularly polarized X-rays at specific core-level absorption edges enables quantitative estimation of separate spin and orbital contributions \cite{thole1992x} to the total magnetic moment of individual elements even within complex layered structures \cite{van2014x,vaz2025x}. Thanks to XMCD high sensitivity, a precise analysis of interfacial and surface spin states becomes accessible from otherwise small magnetic signals in atomic monolayers, buried interfaces, and magnetically compensated lattices.  It has been thus decisive in solving critical questions in complex material systems, such as topological magnetic materials \cite{fukushima2024direct,liu2025unusually, kagerer2023two}, molecular magnets \cite{lodi2011coupling,stepanow2010giant,hu2023high}, spin-interfaces \cite{shi2014hybrid,bedoya2018interface}, proximity-induced magnetism \cite{valvidares2016absence,figueroa2020absence}, collinear and non-collinear antiferromagnets \cite{rimmler2023atomic,safeer2026atomic} and the recently discovered altermagnets \cite{hariki2024x,curbelo2026probing,li2026x}.  The field of low-dimensional magnetism has particularly benefited from XMCD to reveal or discard intrinsic magnetic behavior in the early days - as for instance the controversial case of room-temperature ferromagnetism in $VSe_2$ \cite{bonilla2018strong,fumega2019absence,feng2018electronic}. Since then, the development of surface-science-compatible growth methods for 2D magnets has gained interest, achieving breakthroughs in the field  \cite{liu2017wafer, bedoya2021intrinsic,chen2019direct,amini2024atomic,terakawa2026proximity}. Precisely this kind of ultra-high vacuum, layer-by-layer growth, such as molecular-beam epitaxy (MBE), is highly suited to track the phenomena that emerge at the atomic limit on surfaces and interfaces. Since the surface of a solid naturally exhibits properties distinct from the bulk, the assembly of thin film heterostructures must account for characteristics arising from this reduced dimensionality, such as limited coordination sites, symmetry breaking, proximity effects, and quantum confinement. In magnetism, these factors contribute to the drastic reduction in the critical temperature ($T_C$) for magnetic ordering when approaching the monolayer limit in ultrathin films. In general terms, a low coordination number (\textit{z}), \textit{i.e., reduced sites of coordination with nearest-neighbor atoms}, correlates proportionally with the critical temperature, as $T_C{(t)}$ $\approx$ $z(t)$, where $z(t)$ is the average coordination number at thickness t\cite{rocca2021springer,jensen1996surface}. Therefore, lowering the thickness of the film is expected to cause a proportional decrease in $T_C{(t)}$.

From a more practical perspective, the magnetic properties of thin films are strongly influenced by the preparation conditions \cite{bedoya2021material,wang2022magnetic}, and a combination of factors, including morphology, lattice symmetry, and interlayer spacing, reshapes the magnitudes of magnetic anisotropy and critical temperature \cite{zhang2001thickness, rocca2021springer}.  In the case of prototypical van der Waals ferromagnets such as $CrX_3 (X: Cl, Br, I)$ and $Cr_2Ge_2Te_6$ \cite{bedoya2021intrinsic,gong2017discovery, huang2017layer, kezilebieke2021electronic}, the Curie Temperature in the monolayer limit remains well below room temperature, presenting a limitation for potential applications.  Doping, gating, strain, and intercalation, among other strategies, have been proven useful to mitigate such constraints\cite{o2022enhanced,fu2025electric, verzhbitskiy2020controlling, jiang2018controlling, wang2024room}.  On the other hand, $Fe_{3-5}GeTe_2$ (FGT) is a metallic van der Waals ferromagnetic family with an intrinsically high Curie-Temperature that presents one of the most versatile set of properties, including; spin textures, \textit{e.g., skyrmions} \cite{ding2019observation,park2021neel}, large anomalous and planar Hall effect \cite{ribeiro2022large,khan2026tuning, macy2021magnetic, you2019angular}, giant tunneling Magnetoresistance (TMR) \cite{yuan2026fe3gate2,pan2024room,wang2018tunneling,wang2025large}, and exchange bias \cite{zhu2020exchange}. The FGT crystal structures differ not only in sublayer thickness but also in the coordination between Fe and Ge within the van der Waals gap between the Te layers \cite{joe2021iron}. The long-range magnetic order and large Curie temperature observed even in a few layers of the FGT compounds are primarily attributed to magnetocrystalline anisotropy (MCA) in single-layer systems \cite{ribeiro2022large,liu2022layer} and proximity effects in heterostructures \cite{lv2025proximity,wang2020above}.
While $Fe_5GT$ samples grown using CVT  result in a first-order transition around $\sim 100 K$ with $T_c$  ranging from $\sim$270 K to 310 K \cite{may2019physical, may2019ferromagnetism},
Molecular beam epitaxy (MBE) of stoichiometric $Fe_5GeTe_2$ delivers a  $T_C$ of $\sim$ 229.4 K at 2 nm thickness and 292.6 K at 12 nm thickness \cite{ribeiro2022large}. The latter approach yields uniform $F_5GT$ films with in-plane magnetic anisotropy (IMA) and the absence of anomalies in the temperature dependence. Leveraging the advantages of MBE growth, in our previous work \cite{silinskas2024self} we achieved a record Curie temperature of 375-380 K in $Fe_{5+x}GeTe_2$ thin films (18nm-36nm) without co-doping or strain tuning, attributed to the enhancement of interlayer exchange coupling resulting from the self-intercalation of Fe atoms into the van der Waals gap in the crystal structure. It is therefore interesting to investigate whether the effect of self-intercalation, leading to an exceptionally high Tc, still applies in the ultra-thin regime, \textit{i.e., below 10nm.}

In this work, we study the thickness-dependent magnetic properties of epitaxially grown van der Waals $Fe_5GeTe_2$/ $Al_2O_3$ $(0001)$, via multimode X-ray magnetic circular dichroism (XMCD). We investigate films from 11 nm to 5 nm in thickness, which follow the same growth parameters as in our previous work \cite{silinskas2024self}, resulting in self-intercalation of Fe atoms. Interestingly, the magnetic anisotropy field $H_K$ reduces by $\sim50\%$ at 5nm thickness due to weakening of both shape and magnetocrystalline anisotropy, the latter arising from a substantial reduction in the orbital moment anisotropy as determined from XMCD sum rules.  On the other hand, the magnitude of effective Fe magnetic moments ($\mu_B$) does not change much with thickness and are within the range of values reported in literature for $Fe_5GeTe_2$ thin films\cite{liu2017wafer,liu2022layer,ribeiro2022large,khan2026tuning,lv2025proximity,silinskas2024self,wang2025room}, with the thinnest 5 nm film (2 u.c.) exhibiting 1.34$\mu_B$/Fe atom. The critical temperature ($T_C$) remains nearly constant in the studied thickness range, indicating that self-intercalation of Fe in the van der Waals gap is efficiently achieved down to 2 unit cells. Our findings, based on systematic, quantifiable XMCD spectroscopy data, establish an important basis for understanding the different evolution of magnetic parameters in atomically thin, room-temperature van der Waals magnets with high potential for spintronic devices.

\section{Results and Discussion}
\begin{figure}[ht]
 \centering
        \includegraphics[width=1\textwidth]{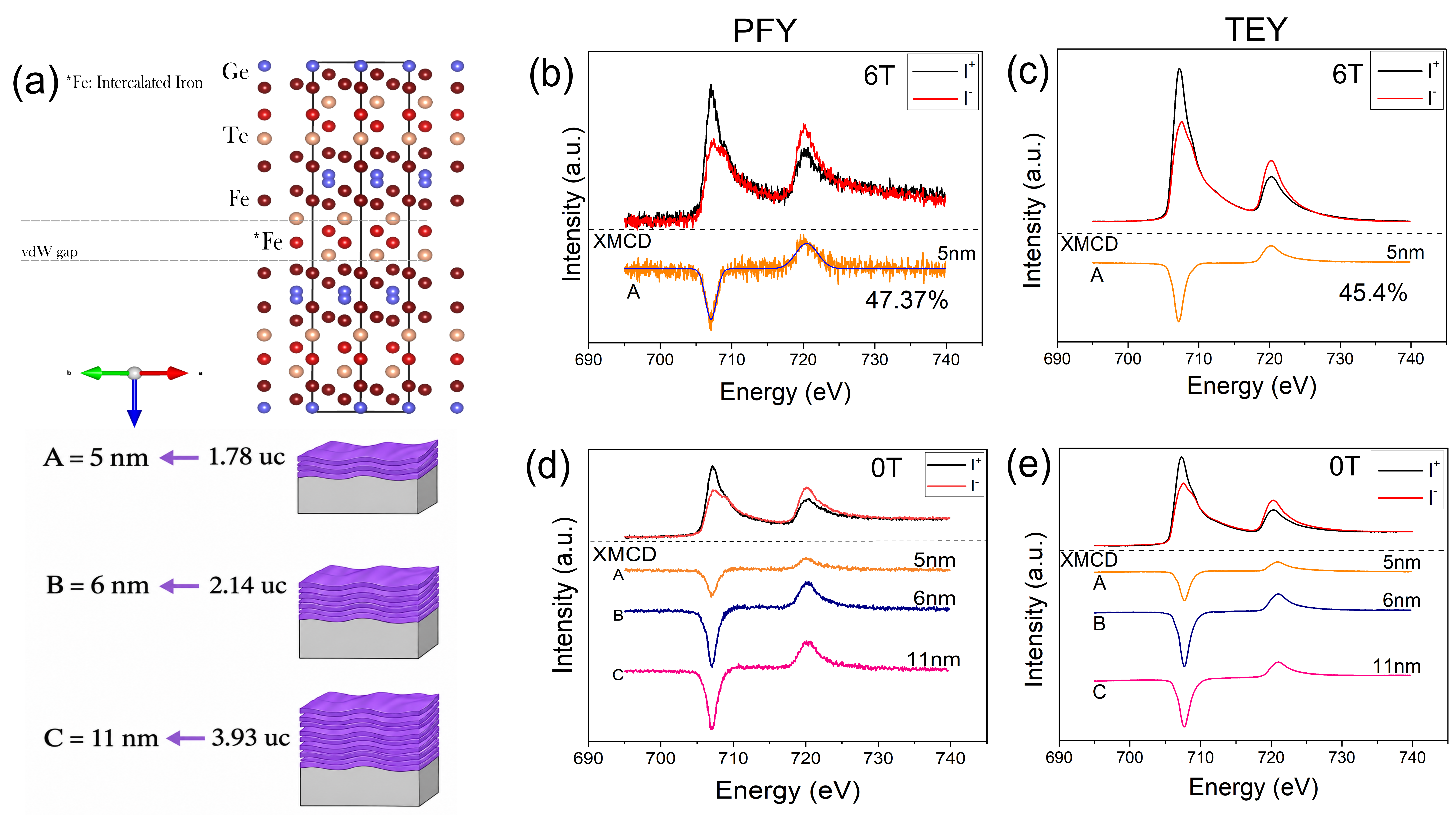}
 \caption{(a) Side view of film unit cell structure and illustration of the thickness dependence and the corresponding unit cell numbers. (b–e) X-ray absorption spectroscopy (XAS) with different photon helicities ($I^+$ /$I^-$) and the resulting XMCD spectra at the Fe $L_{2,3}$ edge. Samples A, B, and C were measured at 2 K, both with a saturation field of 6 T and at remanence (0 T) using partial fluorescence yield (b,d) and total electron yield (c,e), respectively.}

\label{fig1}
\end{figure}

\justifying
The growth methodology used in this investigation is based on our previous work \cite{silinskas2024self}. Three samples with reduced thickness were prepared (11 nm, 6 nm, and 5 nm), denoted  C, B, and A, respectively, and finished with a Te-capping layer to prevent oxidation. The equivalent amount of unit cells of  $Fe_5GeTe_2$ (considering $c = 2.8$ nm) is displayed in Fig.\ref{fig1}(a), along with a cross-sectional scheme of the atomic structure. The magnetic properties were characterized via X-ray absorption spectroscopy (XAS) and X-ray magnetic circular dichroism (XMCD) at the BOREAS beamline \cite{barla2016design} using the HECTOR high-field vector magnet under ultra-high vacuum conditions ($p \le 10^{-10}$ mbar), employing fully circularly polarized x-rays (p$\leq$99\%) produced by an APPLE-II type undulator. Measurements were performed both in total electron yield (TEY) mode, measuring the sample-to-ground drain current through a Keithley current amplifier, and in the partial fluorescence yield (PFY) mode employing an energy-discriminating silicon drift detector (SDD) with an energy resolution of $\sim$ 150 eV at the Fe emission line. The XMCD measurements were performed either with x-rays impinging at normal incidence (NI) or at 70 degrees incidence (GI) with the applied field collinear to the X-ray beam.

\begin{figure}[t]
 \centering
 \includegraphics[width=1\textwidth]{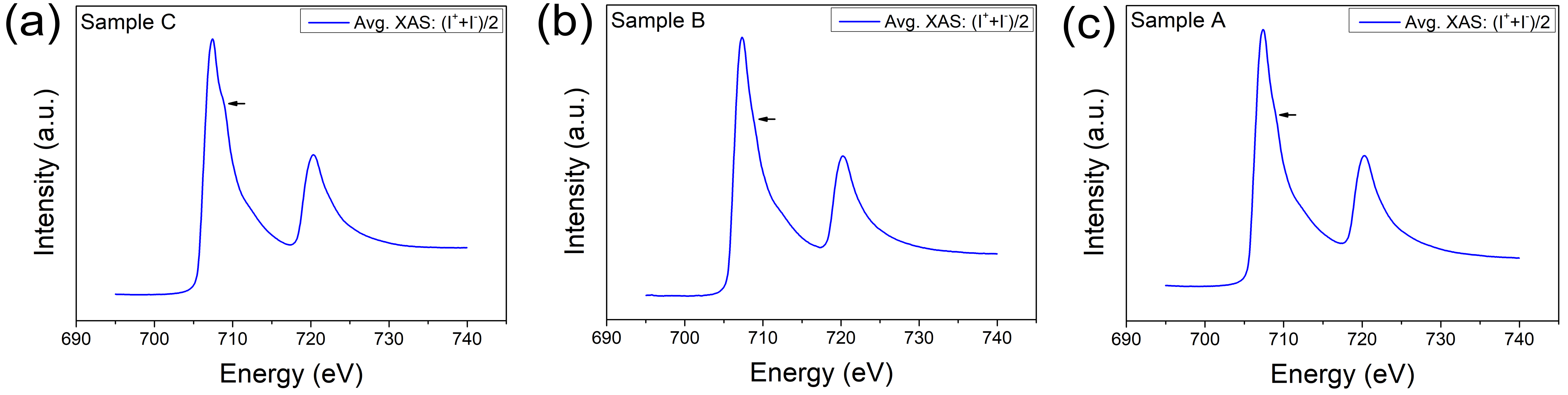}
 \caption{X-ray absorption spectra at the Fe $L_{2,3}$ edge; (a),(b), and (c) sections correspond respectively to samples C, B, and A, in descending order of thickness. The black arrow marks the presence of Fe-oxide states at 708.81 eV. \href{https://publishingsupport.iopscience.iop.org/publishing-support/authors/authoring-for-journals/writing-journal-article/\#figures}{https://publishingsupport.iopscience.iop.org/publishing-support/authors/authoring-for-journals/writing-journal-article/\#figures}}
\label{fig6}
\end{figure}

The advantage of this simultaneous multi-mode detection scheme is the sensitivity to different depths of the thin films, determined by the different escape length of the X-ray-excited decay channels (secondary electrons in the TEY case and photons in PFY). \cite{van2014x}. The probing depth for TEY is about 5-10 nm, and in PFY it is typically a few hundreds of nm \cite{van2014x}, meaning that PFY probes the entire depth of our $Fe_5GeTe_2$ films. Fig. \ref {fig1}  gives an overview of the XMCD characterization of the films in both detection modes. The XMCD signal, corresponding to the difference between the helicity-dependent ( $I^+$ and $I^-$ ) absorption at Fe $L_{3,2}$ edges, is shown in the lower section of each panel. Normalization of the XMCD signal by the intensity of average XAS (i.e. $(I^++I^-)/2$ ) at the $L_3$ edge energy ($\frac{XMCD_{L3}}{XAS_{L3}}$) reveals a significant magnitude of $47\%$ in PFY and $45\%$ in TEY for the thinnest sample (A= 5 nm ) when a 6 T field is applied in grazing-incidence (GI) geometry, i.e., almost along the easy plane of the film. In the case of PFY at 6 T, the XAS intensity at the $L_3$ peak was obtained after Gaussian fitting of the spectra to smooth out the noise (Fig. \ref {fig1} b).  The lower half of \ref{fig1}(d) and (e) provides a qualitative comparison of the XMCD signals at 0T (remanence) across the three samples, using both detection methods (PFY and TEY, respectively). As for PFY, which probes over the whole sample thickness, the normalized XMCD values (as percentages) corresponding to remanence and saturation magnetization ($M_r$ and $M_s$) exhibit an increasing trend with thickness, as shown in Table \ref{tab1}.  However, this does not hold for TEY detection, as the normalized XMCD value of the 11nm thick sample appears to be unexpectedly lower. In order to get a more quantitative estimation, we evaluated the total effective magnetic moment via sum rules \cite{chen1995experimental,stepanow2010giant}, using the value of the number of holes ($n_h$) reported previously for ultrathin  $Fe_5GeTe_2$  \cite{ribeiro2022large,lv2023large}. Due to the known invalidity of the XMCD sum-rules for FY measurements\cite{liu2017_TFYXMCD}, the sum rules were employed on the TEY-acquired data. As shown in Table \ref{tab1}, the sample with the largest thickness (11nm) still exhibits a lower magnetic moment than the one expected from the PFY data trend. 
The discrepancy between TEY and PFY XMCD signals observed in the 11nm-thick sample can be attributed to a subtle partial oxidation of the magnetic film through the Te capping layer, as evidenced by the higher photon energy shoulder (708.9 eV) present in the TEY-acquired XAS spectra, marked by arrows in Fig.\ref{fig6}. This indicates a finite permeability of the Te capping layer that depends on the exposure time of these samples to the atmosphere.
We note that even this subtle XAS lineshape change, for instance between samples C and B (Figure 3a,b) result in a sizable underestimation of the magnetic moments ($\Delta M = 0.15 \mu_B$), leading to apparent anomalies in the thickness dependence.  This underestimation is considerably lower for the thinnest sample (Sample A - 5 nm), where no apparent oxidation is observed, and thus its 18$\%$ magnetic moment reduction can be ascribed to a purely thickness-related effect, also corroborated by the similar magnetization trend obtained by PFY.  This underlines the importance of applying both XMCD detection methods (PFY + TEY) to distinguish intrinsic anomalous behaviour from sample imperfections impacting the quantification of the magnetic moment.

\begin{figure}[ht]
 \centering
        \includegraphics[width=1\textwidth]{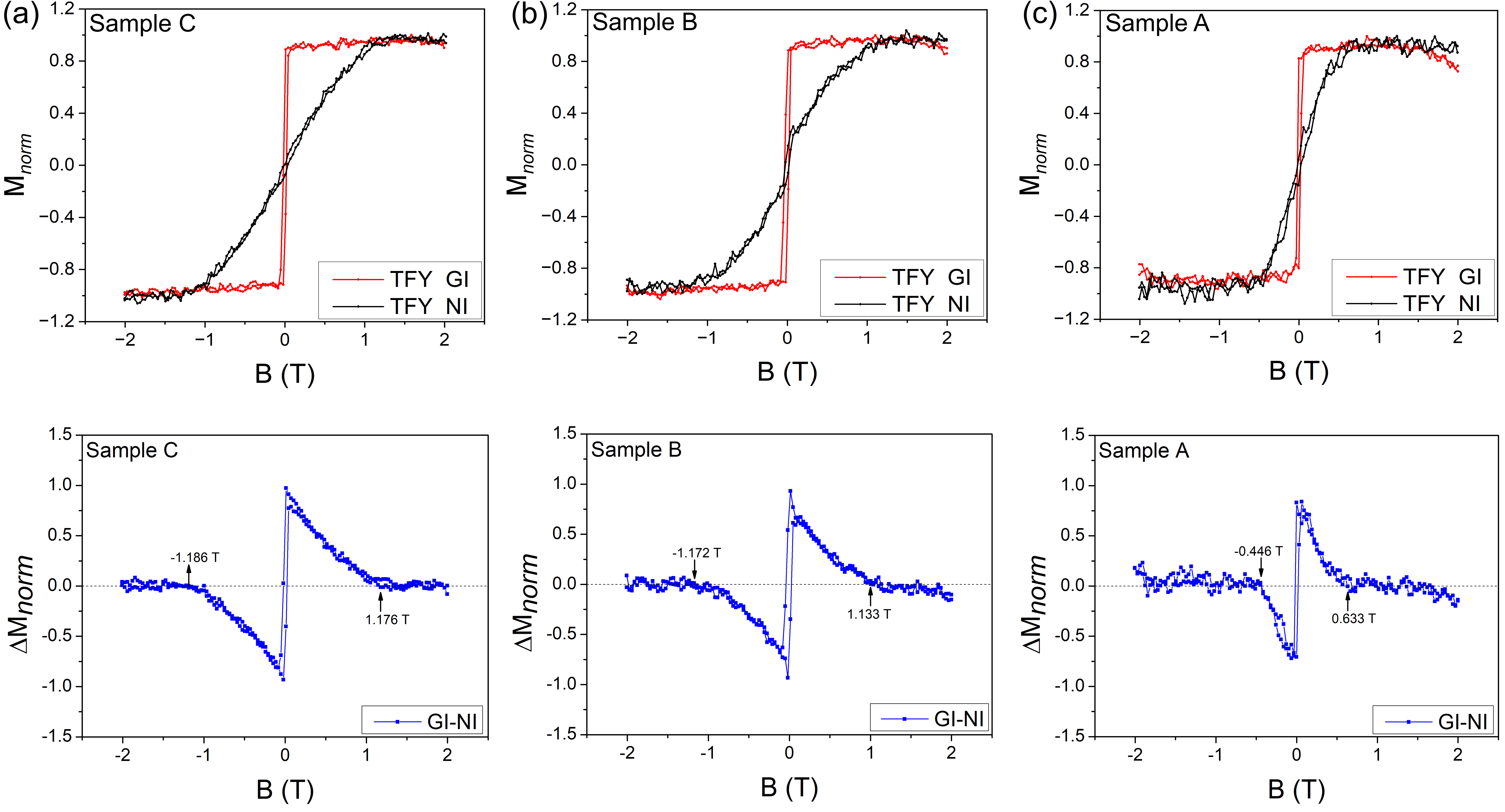}
 \caption{Determination of anisotropy fields. (a),(b), and (c) sections correspond to samples C, B, and A, in descending order of thickness. In the top half, the field-dependent XMCD measurements at out-of-plane/normal incidence (NI) are shown in black, and in-plane/grazing incidence (GI) in red. The bottom half shows the difference between normalized NI and GI spectra; the point where the difference plot becomes zero (both from positive and negative fields) defines the anisotropy field $H_K$.
 \href{https://publishingsupport.iopscience.iop.org/publishing-support/authors/authoring-for-journals/writing-journal-article/\#figures}{https://publishingsupport.iopscience.iop.org/publishing-support/authors/authoring-for-journals/writing-journal-article/\#figures}}
\label{fig2}
\end{figure}

Field-dependent XMCD measurements are taken in grazing (GI) and normal incidence (NI) geometry and measured by PFY- to avoid the known low-field artefacts of escaping electrons in TEY, as shown in Fig. \ref{fig2}.  An unambiguous in-plane magnetic easy axis is observed across all samples, with square-shaped hysteresis loops and very small coercive fields at GI.  This is in agreement with the tendency towards in-plane magnetization in thin films with a uniform and flat surface induced by shape anisotropy \cite{johnson1996magnetic,rocca2021springer}. The bottom half of Fig. \ref{fig2} shows the determination of anisotropy fields ($H_K$) extracted from the difference between the normalized out-of-plane and in-plane field-dependent hysteresis loops, taking the average value from this difference at negative and positive field branches. The values range from a minimum of 0.539 T (sample A) to a maximum of 1.181 T (sample C). The samples C and B show $H_K$ values in well agreement with the reported values for Fe self-intercalated $F_5GT$ films of 38nm and 18 nm \cite{silinskas2024self}, but much lower (a factor of 0.5) of what is observed in 2 nm and 12 nm post-growth annealed $F_5GT$ films showing no indication of self-intercalation \cite{ribeiro2022large}. On the other hand, studies on a 15 nm thick $F_5GT$ film grown on graphene evidence a very small $H_K$ value\cite{lv2023large}, almost negligible in comparison to what we found in this study.  These facts suggest that $H_K$ in $Fe_5GeTe_2$ epitaxial films is particularly sensitive to modifications in the atomic structure (such as self-intercalation sites) and substrate-induced effects\cite{ngo2014perpendicular,xie2026magnetic,le2019magnetocrystalline}.

\begin{figure}[ht]
 \centering
        \includegraphics[width=1\textwidth]{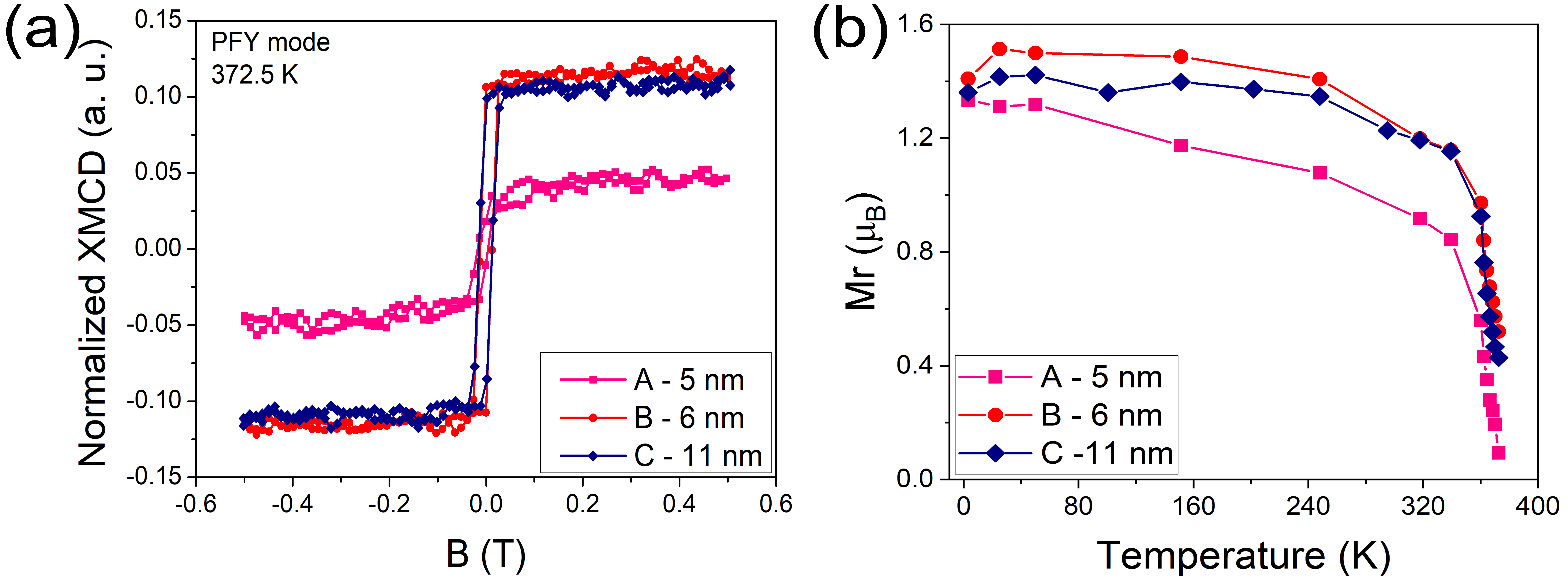}
 \caption{(a) Field-dependent XMCD hysteresis loops at grazing incidence of samples C-A, respectively, taken at 372.5 K with partial fluorescence yield. (b) Temperature dependence of the remanence (XMCD at B=0), showing a pronounced drop above 350 K for all samples.
 \href{https://publishingsupport.iopscience.iop.org/publishing-support/authors/authoring-for-journals/writing-journal-article/\#figures}{https://publishingsupport.iopscience.iop.org/publishing-support/authors/authoring-for-journals/writing-journal-article/\#figures}}
\label{fig3}
\end{figure}

Fig.\ref{fig3} a shows the XMCD hysteresis loops at the highest acquired temperature (T = 372.5 K)  measured in PFY (normalized to the XAS pre-edge intensity).  While for the 11nm and 6nm sample the hysteresis loops remain with high remanence and low coercivity, qualitatively similar as the ones acquired at low temperatures, the 5nm film exhibit a rather S-shaped loop with reduced remanence, indicating the vicinity of the Curie temperature.  In order to track the full temperature evolution of the magnetic ordering, we measured the XMCD signal at B=0 (which corresponds to the remanent magnetization $M_r$) with finer temperature steps (Fig.\ref{fig3}. b) and scaled it to $\mu_B$/atom following sum-rules \cite{thole1992x,chen1995experimental,vaz2025x} analysis of the XMCD spectra at 6T  ($M_{sat}$)  in TEY. The drop to $M_r$ = 0 could not be reached as further heating beyond the phase transition was not feasible due to the sample stage heater limitation at the beamline end station.

\begin{figure}[ht]
 \centering
        \includegraphics[width=0.9\textwidth]{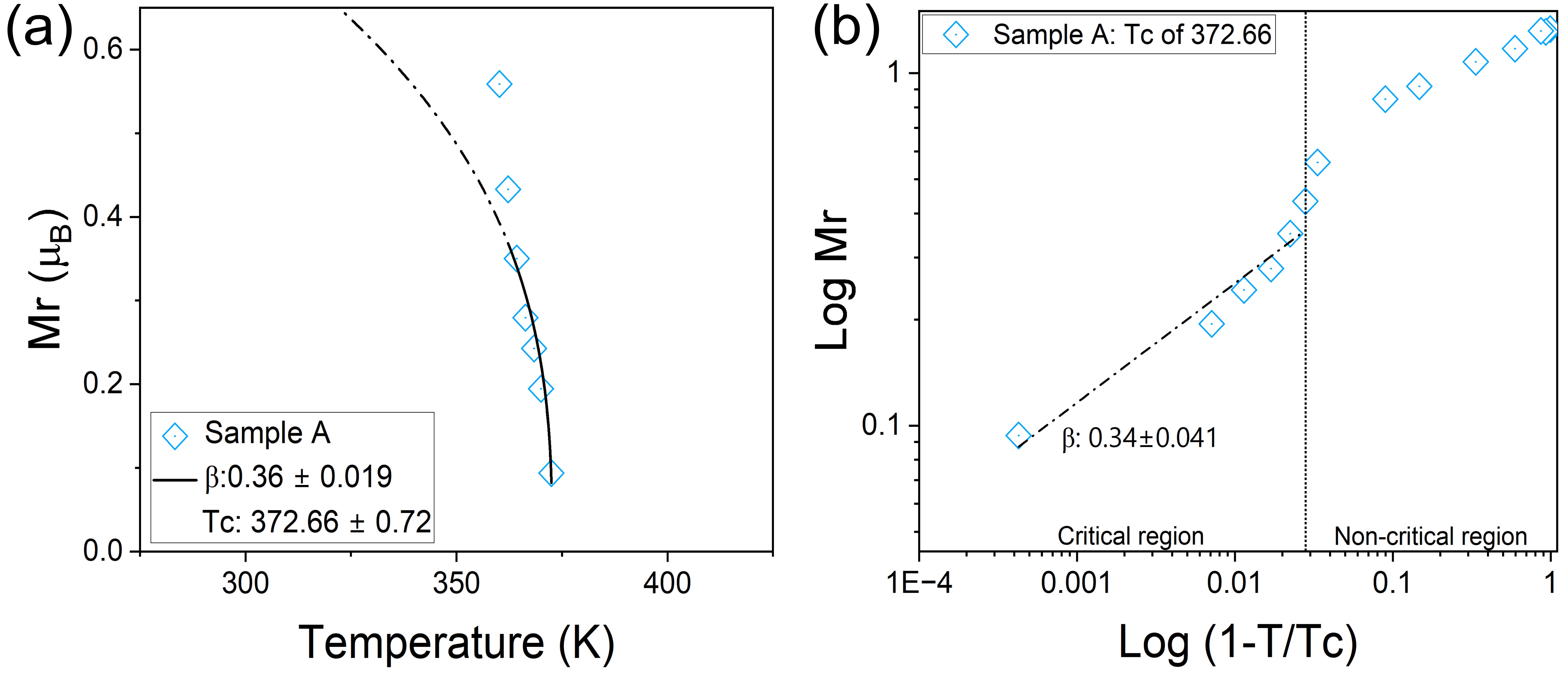}
 \caption{(a) $M=M_0(1-\frac{T}{T_c})^{\beta}$ scaling fit of the remanent magnetic moment in sample A. The fitting temperature window is set from 362 to 372.5K, and the obtained quantities are displayed in the legend.     (b) Logarithmic representation of the remanent magnetic moment by ($1-\frac{T}{T_c}$) and validation of the selected critical region.
 \href{https://publishingsupport.iopscience.iop.org/publishing-support/authors/authoring-for-journals/writing-journal-article/\#figures}{https://publishingsupport.iopscience.iop.org/publishing-support/authors/authoring-for-journals/writing-journal-article/\#figures}}
\label{fig4}
\end{figure}

The temperature-dependent curves were fitted using the known power law for critical exponent scaling, $M=M_0(1-\frac{T}{T_c})^{\beta}$ (Fig. \ref{fig4} (a)) within a critical range of less than 5$\%$ of the expected $T_c$ value.  Specifically, this range spans from $\sim 362$ up to 372.5 K for sample A, and yields a $T_c = (372.7 +- 0.7)$ and a critical exponent $\beta=(0.36+-0.02)$, falling in the range of 3D universality models, such as 3D XY ($\beta$=0.348)\cite{campostrini2001critical} and 3D Heisenberg ($\beta$=0.365) \cite{arrott1957criterion}. Although the universality class cannot be unambiguously determined due to lack of further critical exponents (such as the susceptibility order parameter $\gamma$ )\cite{cheng2026automated}, it is clear that our thinnest sample (2.u.c) still behaves as a 3D system, highlighting the role of self-intercalation in enhancing interlayer interactions (towards the third dimension) even in the ultrathin limit.  This is corroborated by the fact that our inferred $\beta$ exponent is higher than $Fe_5GeTe_2$ epitaxial films without self-intercalation ($\beta$= 0.29) \cite{ribeiro2022large} and are rather close to $Fe_5GeTe_2$  bulk crystals \cite{li2020magnetic,liang2024anisotropic}.

Samples C and B, however,  still present remanent magnetization values at 372.5K which correspond to  $50\%$ and $33.3\%$ of the low-temperature $M_r$; these values are far from reaching the critical region of the phase transition. Consequently, the extracted values for the Curie temperature should be considered rough, non-deterministic estimates. As shown in Table 1, the similarly high \textbf{$T_C$} present in all our samples contradicts the predicted decay of $T_C$ scaling with thickness $t$ with relation to average coordination sites,  $T_C{(t)}$ $\approx$ $z(t)$) where $z(t)=z_b - 2\frac{z_b-z_i}{t}$ and $z_b$ and $z_i$ are coordination sites in bulk and at the interface, respectively\cite{rocca2021springer}. The model would account for a 13 percent decrease in $T_C$ (around 50K) by decreasing the thickness from 6nm to 5nm, unlike the difference of 2 K (considering the error bars) observed experimentally.  Maintaining a nearly thickness-independent  $T_C$  is thus a direct consequence of controlled growth engineering, with Fe self-intercalation providing a key stabilization of both intra- and interlayer magnetic coupling \cite{silinskas2024self,zhou2023tuning}.

\begin{figure}[ht]
 \centering
        \includegraphics[width=0.9\textwidth]{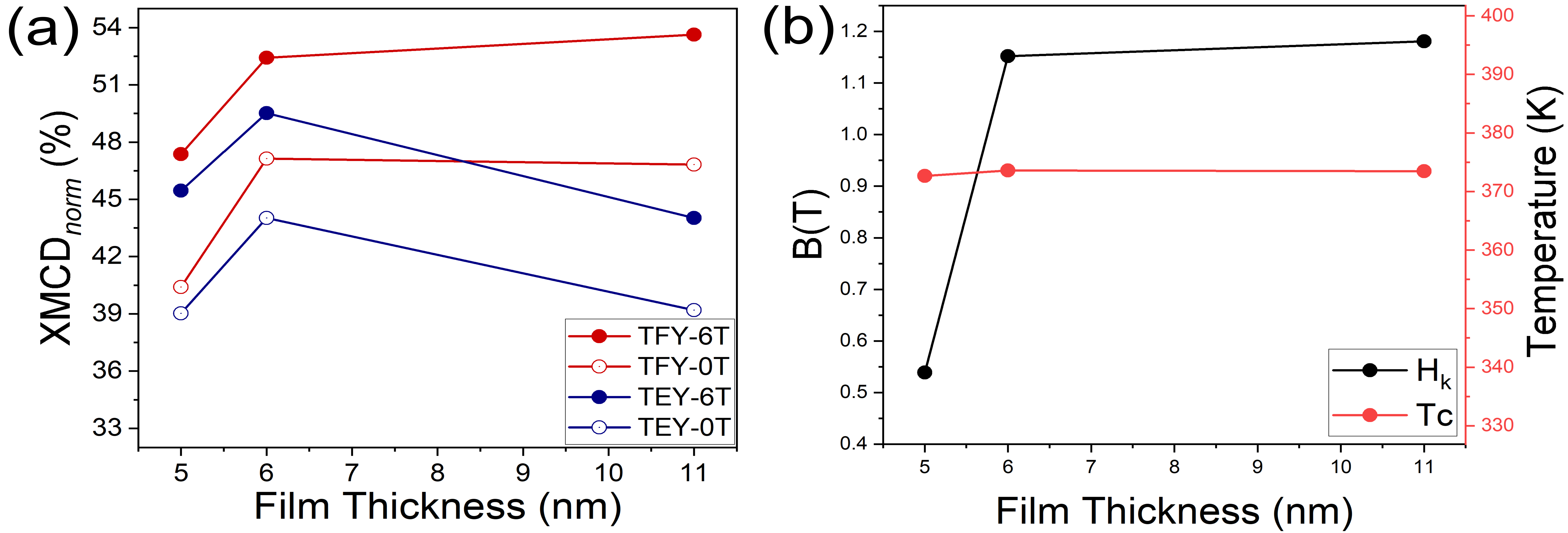}
 \caption{(a) Summary of normalized magnetization estimates between PFY and TEY detection modes at saturation 6T and remanence 0T, across all samples. The low TEY values at 11nm thickness arise from an underestimation due to a Fe-O surface contribution. (b) Thickness dependence of anisotropy fields and Curie Temperature. showing contrasting trends.
 \href{https://publishingsupport.iopscience.iop.org/publishing-support/authors/authoring-for-journals/writing-journal-article/\#figures}{https://publishingsupport.iopscience.iop.org/publishing-support/authors/authoring-for-journals/writing-journal-article/\#figures}}
\label{fig5}
\end{figure}

One noteworthy feature is that, unlike Tc, the thickness-dependence of $H_K$ is found to have a drastic drop for the 5 nm thin film. Both trends are contrasted in Fig( \ref{fig5}(b)), Since $H_K$ scales with magnetic anisotropy energy \textit{K}/$K_{eff}$ ( $K_{eff}$= $K_{V} + 2K_{S}/t$), and the surface portion ($K_S$) of $K_{eff}$ varies inversely proportional with thickness \textit{t} , we expect a gradual, monotonic decrease of $H_K$ by considering the shape anisotropy term \cite{ikeda2010perpendicular, johnson1996magnetic}. The volume term $K_V$ also accounts for the magnetocrystalline anisotropy (MCA), which originates from the anisotropy of the orbital magnetic moment, $m_L$ (\textit{i.e.}, MCA $\approx$ $\Delta m_L=m^{NI}_L - m^{GI}_L$) as given by Bruno's model\cite{bruno1989tight}, a quantity which can be reliably derived from the XMCD sum rules \cite{thole1992x,chen1995experimental}. For the three thicknesses reported in this study, the $\Delta m_L$ values were found to be 0.06, -0.02, and -0.05 for 11, 6 and 5nm thickness, respectively, in $\mu_B$/Fe atom. For 11nm film, both the shape anisotropy term and the MCA contribution tend to favor in-plane magnetic alignment, while the magnitude of the MCA term for 6nm film, even with its negative sign, is not enough to compete with the increased contribution of the $K_S$ term, and thus the $H_K$ value is only slightly reduced. However, for the 5 nm film the MCA contribution, with its larger negative magnitude, turns out to be high enough to compete against shape anisotropy and reduce $H_K$ by $\sim$50$\%$. Thus, the decrease of $H_K$ could potentially be attributed to the competing MCA and $K_S$ terms as $H_K$ = $-2|K_{eff}|$/$\mu_0M_S$. It is also worth taking into account that no systematic thickness-dependent study reports such a drastic drop in $H_K$, such that this phenomenon begs further investigation.

\begin{table}[ht]
 \caption{Summary of the magnetic properties of samples A, B, and C, in perspective.}
\centering
\normalsize
\renewcommand{\arraystretch}{1.15}
\setlength{\tabcolsep}{2.5pt}
\begin{tabular}{l c c c c c c c c}
\hline
System & \shortstack{$M_{\mathrm{SAT}}$\\($\mu_B$/Fe atom)} & \shortstack{$\mathrm{XMCD}_{\mathrm{SAT}}$\\(\%)-PFY} & \shortstack{$\mathrm{XMCD}_{\mathrm{SAT}}$\\(\%)-TEY} & \shortstack{$\mathrm{XMCD}_{\mathrm{ReM}}$\\(\%)-PFY} & \shortstack{$\mathrm{XMCD}_{\mathrm{ReM}}$\\(\%)-TEY} & $\Delta m_L$ & $H_K$ & $T_C$ \\
\hline
C: 11 nm & 1.48 $\pm$ 0.2 & 53.63 & 44.03 & 46.82 & 39.19 &0.06 & 1.181 & $\sim 373.45 \pm 1.87$ \\
B: 6 nm & 1.63 $\pm$ 0.25 & 52.42 & 49.52 & 47.14 & 44.02 & -0.02 & 1.152 & $\sim 373.60 \pm 1.62$ \\
A: 5 nm & 1.34 $\pm$ 0.1 & 47.37 & 45.45 & 40.41 & 39.02 & -0.05 & 0.539 & $\sim 372.66 \pm 0.72$ \\
\hline
\end{tabular}
\label{tab1}
\end{table}

\newpage
\section{Conclusion}
In conclusion, we have studied the thickness-dependent magnetic properties of the self-intercalated $Fe_5GeTe_2$ thin films down to 5 nm, \textit{i.e., 1.8 unit cells}. The magnitude of normalized XMCD obtained via both detection modes, TEY and PFY, is comparable, indicating homogeneous film growth from the substrate interface to the surface. The multimode TEY and PFY detection sheds light on subtle differences in the XAS Fe $ L_{3,2}$ lineshapes, arising from a small degree of oxidation of the $Fe_5GeTe_2$ surface through the capping layer, and leading to a correction in the determination of magnetic moments via XMCD sum rules. Taking also our previous work on thicker films into account \cite{silinskas2024self}, the magnitude of the magnetic moments and the Curie Temperature show an overall negligible thickness dependence. Only a moderate reduction of the magnetic moment and a slight reduction of Tc were found at 5nm thickness, highlighting the robustness of the self-intercalation effect at least up to 2 unit cells. On the other hand,  the anisotropy field $H_K$ dropped drastically by $\sim$50$\%$ due to the effect of shape anisotropy and a negative contribution of MCA with reduced thickness, dictated by the orbital moment anisotropy and quantified by XMCD sum rules. This study showcases self-intercalation as a pertinent strategy to boost magnetic critical temperature in van der Waals magnets while maintaining the strength of the magnetization down to few-layer limits, and to further explore its effects on magnetic textures and 2D spintronic device performance.

\newpage
\ack{A.B.-P. and P.G. thank CELLS-ALBA for the allocation of synchrotron radiation beamtime under granted proposals No. 2022097135 and No. 2022025755. A.B.-P. acknowledges support from the Generalitat Valenciana (Grant No. CIDEGENT/2021/005) and from the Spanish MCIU (Grant No. PID2023-149494NB-C31).}

\funding{Generalitat Valenciana (Grant No. CIDEGENT/2021/005) and 
Spanish MCIU (Grant No. PID2023-149494NB-C31).}

\roles{$\dagger$ Authors contributed equally to this work; carried out part of the magnetic characterization by XAS/XMCD, analyzed the data, and wrote the manuscript. P.G. assisted and performed the XAS/XMCD experiments in ALBA. M.S. and S.S.P. contributed to film growth. A.B.-P co-wrote the manuscript and supervised the project. All authors discussed the data and commented on the manuscript.} 

\data{Sample text inserted for demonstration.}

\suppdata{Sample text inserted for demonstration.}

\nocite{*}
\bibliography{ref}

\end{document}